\pdfoutput=1
\documentclass[pdflatex,sn-nature]{sn-jnl}

\usepackage{graphicx}
\usepackage{booktabs}
\usepackage{makecell}
\usepackage{multirow}
\usepackage{array}
\usepackage{threeparttable}
\usepackage{siunitx}
\usepackage{xltabular}
\usepackage{tikz}
\usetikzlibrary{arrows.meta,calc,positioning}
\usepackage{lmodern}

\usepackage{pdflscape}
\usepackage{rotating}

\makeatletter
\newenvironment{portraitfigureblock}{%
  \clearpage\thispagestyle{plain}\par\vspace*{\fill}\noindent
  \begin{minipage}{\textwidth}\centering\def\@captype{figure}%
}{%
  \end{minipage}\par\vspace*{\fill}\clearpage%
}
\newenvironment{portraittableblock}{%
  \clearpage\thispagestyle{plain}\par\vspace*{\fill}\noindent
  \begin{minipage}{\textwidth}\centering\def\@captype{table}%
}{%
  \end{minipage}\par\vspace*{\fill}\clearpage%
}

\def\ps@plain{%
  \let\@mkboth\@gobbletwo
  \let\@oddhead\@empty
  \let\@evenhead\@empty
  \def\@oddfoot{\vbox to 18pt{\vfill\reset@font\rmfamily\hfil\thepage\hfil}}%
  \let\@evenfoot\@oddfoot
}
\makeatother

\usepackage{amsmath,amssymb}
\usepackage{amsthm}

\usepackage{algorithm}
\usepackage{algpseudocode}

\usepackage[title]{appendix}
\usepackage{xcolor}
\usepackage{textcomp}
\usepackage{manyfoot}
\usepackage{placeins}

\graphicspath{{figures/}}
\hypersetup{hypertexnames=false}
\theoremstyle{thmstyleone}

\theoremstyle{thmstyletwo}

\theoremstyle{thmstylethree}

\begin{document}
\title[BindSeed for de novo binder design]{BindSeed: an agentic cross-species molecular-surface seed platform for \textit{de novo} protein binder design}

\author[1]{\fnm{Fukang} \sur{Ge}}
\equalcont{These authors contributed equally to this work.}

\author[1]{\fnm{Linjie} \sur{Zhang}}
\equalcont{These authors contributed equally to this work.}

\author[1]{\fnm{Danyang} \sur{Chen}}

\author[1]{\fnm{Ziqian} \sur{Guan}}

\author[1]{\fnm{Jiarui} \sur{Zhu}}

\author[1]{\fnm{Qian} \sur{Zhu}}

\author[3]{\fnm{Ziang} \sur{Yao}}

\author*[2]{\fnm{Jinhao} \sur{Bi}}\email{bijinhao@westlake.edu.cn}

\author*[1]{\fnm{Yingying} \sur{Zhu}}\email{zhu\_yingying@gibh.ac.cn}

\affil[1]{\orgname{Guangzhou Institutes of Biomedicine and Health, Chinese Academy of Sciences}, \orgaddress{\city{Guangzhou}, \country{China}}}

\affil[2]{\orgname{Westlake University}, \orgaddress{\city{Hangzhou}, \country{China}}}

\affil[3]{\orgname{Sichuan Energy Internet Research Institute, Tsinghua University}, \orgaddress{\city{Chengdu}, \country{China}}}

\abstract{
Protein molecular surfaces encode determinants of molecular recognition, but MaSIF-seed-based binder design remains difficult to deploy at scale. We present BindSeed, a cross-species resource of reusable molecular-surface seeds for surface-fingerprint-guided protein binder design. The resource contains 71,994 protein structures and 397,654 $\alpha$-helical fragments from human, mouse, cat and dog. In a paired seed benchmark, BindSeed produced higher neural-network and descriptor scores than SURFACE-Bind at 14 of 15 and 13 of 15 matched sites, respectively. Conventional BindSeed-supported grafting produced larger predicted buried interfaces at 10 of 15 sites than standalone RFdiffusion3 (RFD3), whereas retaining BindSeed seeds as motifs for RFD3 scaffolding yielded more favorable interface energies at 12 of 15 sites and larger buried interfaces at 11 of 15 sites. Experimental screening detected expression for 90 of 90 candidates and target binding for 71 of 90 candidates, with submicromolar affinities for four selected TrkA binders. Second, an agentic platform automates end-to-end use of MaSIF-derived seeds, from target preparation and surface mapping through retrieval, generation, evaluation and traceable review, to reduce the learning and software-setup burden for users. BindSeed therefore provides a reusable seed resource that connects surface-guided design with automated execution and experimental evaluation.
}


\maketitle

\section{Introduction}

Protein recognition is encoded by molecular-surface geometry and chemistry. Molecular Surface Interaction Fingerprinting (MaSIF) represents local surface features as numerical fingerprints for ligand-pocket classification, protein--protein interaction-site prediction and complementary-patch search \citep{gainza2020masif}. MaSIF-seed applies this representation to site-specific design by identifying a target patch, retrieving complementary fragments from hundreds of millions of indexed patches, and grafting and refining selected seeds \citep{gainza2023masifseed}. Related surface-learning approaches have since been applied to ligand-induced neosurfaces and surfaceome-scale targetability mapping \citep{marchand2025neosurfaces,balbi2026surfacebind}.

However, routine use of MaSIF-seed remains technically demanding. Although the code and datasets are publicly available, deployment requires an x86/Linux-oriented Docker environment, external dependencies, surface and feature generation, descriptor computation, large fingerprint indices, and downstream redesign and validation \citep{gainza2023masifseed,masifseedsoftware}. The full resource can require terabyte-scale storage, and GPU and distributed preprocessing are recommended at scale \citep{masifseedsoftware}. Researchers without specialist computing expertise must therefore learn the method, configure the environment and construct the database before initiating target-specific design (Fig.~\ref{fig:agentic_platform}a). Automated generative pipelines can reduce manual intervention \citep{pacesa2025bindcraft}, but do not provide a precomputed cross-species atlas of reusable MaSIF-derived seeds.

Here we present BindSeed, a cross-species molecular-surface seed atlas containing 71,994 structures and 397,654 reusable $\alpha$-helical fragments from human, mouse, cat and dog (Fig.~\ref{fig:drylab_benchmark}a) \citep{varadi2024afdb}. Precomputed surface features and fingerprints enable cross-species seed queries without rebuilding the resource for each design campaign. We further developed an agentic layer that exposes the atlas through an end-to-end, traceable workflow (Fig.~\ref{fig:agentic_platform}b), in which the atlas provides the design substrate and the agentic system coordinates its use.

Figure~\ref{fig:agentic_platform}b illustrates the workflow for a natural-language request to design a canine TrkA binder. The platform resolves the target, selects surface sites, maps local features, searches and aligns cross-species seeds, filters and clusters candidates, constructs binders by grafting or motif-conditioned generation, evaluates the resulting complexes, and returns ranked designs with provenance. A language-model planner coordinates specialized tools and validation steps \citep{boiko2023coscientist} within a defined protein-design workflow. This organization reduces the need to reproduce each software and data-management step shown in Fig.~\ref{fig:agentic_platform}a, while retaining structures, scores and decisions for expert review.

We evaluated the workflow from seed retrieval to computational prioritization and experimental testing. At matched sites, BindSeed exceeded SURFACE-Bind neural-network and descriptor scores at 14 of 15 and 13 of 15 sites, respectively (Fig.~\ref{fig:drylab_benchmark}b). BindSeed-supported grafting produced larger predicted buried interfaces than standalone RFdiffusion3 (RFD3) at 10 of 15 sites, whereas motif-conditioned RFD3 produced more favorable interface energies at 12 of 15 sites and larger buried interfaces at 11 of 15 sites (Fig.~\ref{fig:drylab_benchmark}d) \citep{butcher2025rfd3}. Wet-laboratory screening detected expression for all 90 candidates and target binding for 71 of 90 candidates (Fig.~\ref{fig:experimental_validation}b); four selected TrkA binders had submicromolar affinities (Fig.~\ref{fig:experimental_validation}c). Thus, the principal contribution of BindSeed is a validated cross-species MaSIF seed atlas, with agentic orchestration providing an auditable route from target specification to experimentally evaluated designs.

\begin{portraitfigureblock}
\centering
\includegraphics[width=\textwidth]{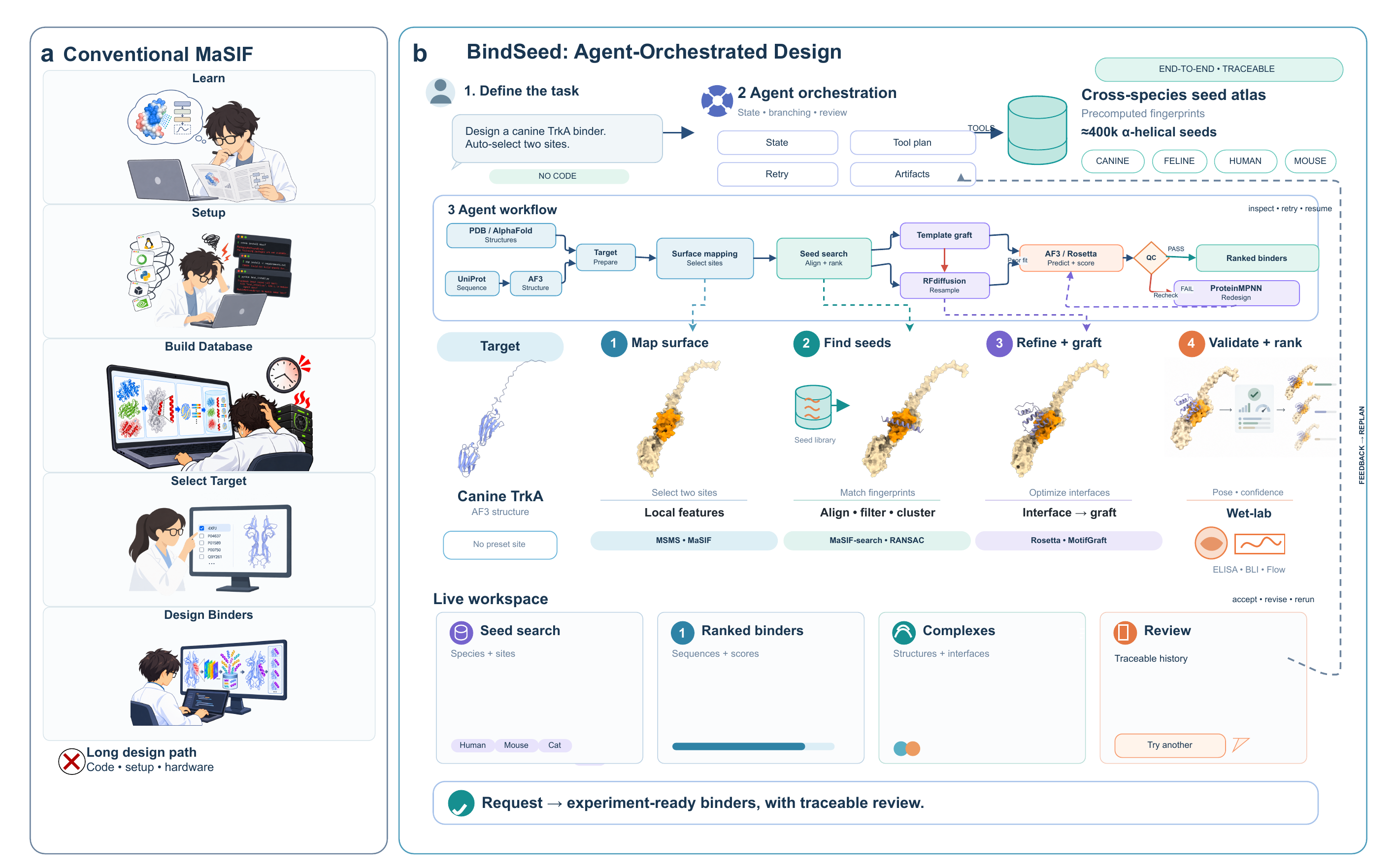}
\caption{\textbf{BindSeed couples a cross-species MaSIF seed atlas to an agentic protein-design workflow.} \textbf{a,} Conventional use of MaSIF-seed requires method familiarization, software and dependency configuration, surface-feature and descriptor generation, construction of large fingerprint indices, and downstream redesign and validation. \textbf{b,} BindSeed provides precomputed surface features and fingerprints for approximately 400,000 $\alpha$-helical seeds spanning human, mouse, cat and dog proteins. In the canine TrkA example, an agentic workflow translates a natural-language request into target resolution, site selection, surface mapping, cross-species seed retrieval and alignment, candidate filtering and clustering, grafting or motif-conditioned generation, complex evaluation and ranked output. Structures, scores and workflow decisions are retained for expert review, and selected designs proceed to experimental evaluation (Fig.~\ref{fig:experimental_validation}).}
\label{fig:agentic_platform}
\end{portraitfigureblock}

\section{Results}

\subsection{Construction, scale and composition of the cross-species seed atlas}

In the current release, BindSeed integrates three-dimensional protein structure
resources from four mammalian species, including human
(\textit{Homo sapiens}), mouse (\textit{Mus musculus}), cat
(\textit{Felis catus}) and dog (\textit{Canis lupus familiaris}).
Table~\ref{tab:BindSeed_resource_scale} reports the species-level numbers of
source structures, curated $\alpha$-helical seeds and precomputed surface
patches, whereas Fig.~\ref{fig:drylab_benchmark}a summarizes the corresponding
resource composition.
Based on these structural resources, $\alpha$-helical fragments were
systematically extracted and curated using a unified processing pipeline.

BindSeed currently contains 71,994 protein structure entries and 397,654
$\alpha$-helical fragments. Helices longer than ten residues were retained,
and local surfaces were annotated with electrostatic potential,
hydrogen-bonding potential, shape index, curvature and hydropathy before
fingerprint computation and indexing. Together, these data establish a large
candidate seed space for molecular-surface-based protein binder design.

In terms of species composition, the human subset contains 19,715 protein
structures and 109,603 $\alpha$-helices, the mouse subset contains 20,104
protein structures and 101,069 $\alpha$-helices, the cat subset contains
181 protein structures and 865 $\alpha$-helices, and the dog subset contains
31,994 protein structures and 186,117 $\alpha$-helices.

The resource table further reports 299,358,705 local patches at a radius of
9~\AA{} and the same number at a radius of 12~\AA{}. These counts define the
size and species composition of the search resource; retrieval quality was
assessed separately in the paired benchmark below. The uneven species counts
also mean that resource scale should not be interpreted as uniform taxonomic
coverage.

\FloatBarrier

\begin{portraittableblock}
\centering
\begin{minipage}{\linewidth}
\caption{Species-level composition of the current BindSeed resource. The table
reports UniProt reference-proteome identifiers and counts of source protein
structures, curated $\alpha$-helical seeds and precomputed local surface patches
at radii of 9 and 12~\AA{}; totals are shown in the final row.}
\label{tab:BindSeed_resource_scale}
\centering
\sffamily\fontsize{6.5pt}{7.4pt}\selectfont
\setlength{\tabcolsep}{1.5pt}
\renewcommand{\arraystretch}{1.12}

\begin{tabular*}{\linewidth}{@{\extracolsep{\fill}}r l l r r r r@{}}
\toprule
No. &
Species &
\makecell[l]{Reference\\proteome ID} &
\makecell[r]{Protein\\structures} &
\makecell[r]{$\alpha$-\\helices} &
\makecell[r]{9 \AA\\patches} &
\makecell[r]{12 \AA\\patches} \\
\midrule

1 & Human (\textit{Homo sapiens}) & UP000005640
& 19,715 & 109,603 & 79,927,906 & 79,927,906 \\

2 & Mouse (\textit{Mus musculus}) & UP000000589
& 20,104 & 101,069 & 77,715,954 & 77,715,954 \\

3 & Cat (\textit{Felis catus}) & UP000011712
& 181 & 865 & 633,363 & 633,363 \\

4 & Dog (\textit{Canis lupus familiaris}) & UP000002254
& 31,994 & 186,117 & 141,081,482 & 141,081,482 \\

\midrule
& \textbf{Total} & --
& \textbf{71,994}
& \textbf{397,654}
& \textbf{299,358,705}
& \textbf{299,358,705} \\

\bottomrule
\end{tabular*}
\end{minipage}
\end{portraittableblock}
\FloatBarrier

\subsection{Seed-level benchmark of retrieval quality}
To evaluate whether BindSeed provides high-quality candidates compatible with
MaSIF-seed-style surface retrieval, we performed a paired seed-level benchmark
against SURFACE-Bind. Following the predefined binding-site matching
procedure, 15 matched target sites from 11 proteins and seven protein families
were retained for comparison. Table~\ref{tab:BindSeed_seed_level_comparison}
reports the paired site-level neural-network (NN) and descriptor scores, and
Fig.~\ref{fig:drylab_benchmark}b summarizes their distributions.

Across the 15 reported site-level values, BindSeed achieved a mean NN score of
0.9808, compared with 0.9650 for SURFACE-Bind, corresponding to an average
improvement of 0.0158. BindSeed
produced a higher NN score at 14 of the 15 matched sites (93.3\%), indicating
that seeds retrieved from BindSeed generally produced more favorable
post-alignment interface geometries following rigid-body registration.

Across the same reported site-level values, BindSeed achieved a mean
Descriptor Similarity Score of 19.1142, compared with 16.7779 for
SURFACE-Bind, corresponding to an average improvement of 2.3362. BindSeed
produced a higher Descriptor Similarity Score
at 13 of the 15 matched sites (86.7\%). The largest improvements were observed
for P35372\_site1, P46098\_site2, and P08887\_site1, with increases of
7.9810, 5.7247, and 4.9598, respectively.

Considering both metrics together, BindSeed simultaneously improved the NN
score and Descriptor Similarity Score at 12 of the 15 matched sites (80.0\%).
These improvements were observed across multiple protein families rather than
being restricted to a single target class. Collectively, these results show
that BindSeed provides $\alpha$-helical seeds with favorable post-alignment
interface geometry and local molecular-surface complementarity, supporting its
use as a reusable seed resource for MaSIF-based protein binder design.

\begin{portraittableblock}
\centering
\begin{minipage}{\linewidth}
\caption{
Paired seed-level comparison of neural-network and descriptor-based scores
between SURFACE-Bind and BindSeed across 15 matched target sites. Differences
are calculated as $\Delta=\mathrm{BindSeed}-\mathrm{SURFACE\mbox{-}Bind}$;
positive values indicate higher scores for BindSeed.
}
\label{tab:BindSeed_seed_level_comparison}
\centering
\sffamily\fontsize{6pt}{6.9pt}\selectfont
\setlength{\tabcolsep}{0.8pt}
\renewcommand{\arraystretch}{1.08}

\begin{tabular*}{\linewidth}{@{\extracolsep{\fill}}llrrrrrr@{}}
\toprule
Family & Target &
\makecell{SURFACE-Bind\\NN score} & \makecell{BindSeed\\NN score} &
$\Delta$NN & \makecell{SURFACE-Bind\\descriptor score} &
\makecell{BindSeed\\descriptor score} & $\Delta$descriptor \\
\midrule
GPCR & P35372\_site1 & 0.9433 & 0.9850 & \textbf{+0.0417} & 16.8999 & 24.8809 & \textbf{+7.9810} \\
Channel & P14867\_site1 & 0.9317 & 0.9672 & \textbf{+0.0355} & 13.7000 & 15.8671 & \textbf{+2.1671} \\
Channel & P14867\_site2 & 0.9588 & 0.9887 & \textbf{+0.0299} & 16.8278 & 17.1433 & \textbf{+0.3155} \\
Channel & P02708\_site1 & 0.9909 & 0.9945 & \textbf{+0.0036} & 21.7168 & 23.4726 & \textbf{+1.7558} \\
Channel & P02708\_site2 & 0.9265 & 0.9522 & \textbf{+0.0257} & 14.3285 & 17.3901 & \textbf{+3.0616} \\
Ligand-gated & Q05586\_site1 & 0.9788 & 0.9836 & \textbf{+0.0048} & 17.0675 & 16.8064 & -0.2611 \\
Ligand-gated & Q05586\_site2 & 0.9875 & 0.9910 & \textbf{+0.0035} & 21.2376 & 21.8563 & \textbf{+0.6187} \\
Ligand-gated & P46098\_site1 & 0.9832 & 0.9864 & \textbf{+0.0032} & 17.4750 & 18.8701 & \textbf{+1.3951} \\
Ligand-gated & P46098\_site2 & 0.9133 & 0.9683 & \textbf{+0.0550} & 11.6267 & 17.3514 & \textbf{+5.7247} \\
Immunoglobulin & P01730\_site2 & 0.9399 & 0.9788 & \textbf{+0.0389} & 13.6487 & 15.3408 & \textbf{+1.6921} \\
IFN receptor & P17181\_site1 & 0.9879 & 0.9934 & \textbf{+0.0055} & 20.2488 & 20.0362 & -0.2126 \\
IFN receptor & P48551\_site1 & 0.9798 & 0.9549 & -0.0249 & 13.9010 & 15.9770 & \textbf{+2.0760} \\
Adhesion & P12830\_site1 & 0.9838 & 0.9864 & \textbf{+0.0026} & 14.8291 & 16.3726 & \textbf{+1.5435} \\
Interleukin receptor & P08887\_site1 & 0.9840 & 0.9886 & \textbf{+0.0046} & 18.9224 & 23.8822 & \textbf{+4.9598} \\
Interleukin receptor & P01589\_site1 & 0.9863 & 0.9937 & \textbf{+0.0074} & 19.2390 & 21.4655 & \textbf{+2.2265} \\
\bottomrule
\end{tabular*}
\end{minipage}
\end{portraittableblock}

\FloatBarrier

\subsection{Binder-level computational benchmark}
To determine whether BindSeed-derived seeds could support full-length protein
binder design, we performed a paired comparison between the
BindSeed-supported MaSIF-seed workflow and standalone RFD3 across 15 target
sites. Each method generated five binder candidates per target site, and the
site-level mean was used for comparison. Table~\ref{tab:bindseed_rfd3_benchmark}
reports the paired interface metrics for each target site, and
Fig.~\ref{fig:drylab_benchmark}c,d summarizes the score distributions and
method-level differences.

\paragraph{BindSeed-supported MaSIF-seed workflow.}

The BindSeed-supported workflow produced a more favorable mean interface
$\Delta G$ at 6 of 15 target sites and a higher interface packstat at 6 of 15
sites. Higher SC values were obtained at 4 of 15 sites. Notably, the
BindSeed-supported workflow generated a larger interface dSASA at 10 of 15
sites, indicating that surface-matched seeds and conventional scaffold
grafting frequently produced extensive binder--target contact surfaces.

Although standalone RFD3 performed better for several metrics and target
sites, the BindSeed-supported workflow was not uniformly inferior. Despite
BindSeed being a searchable seed resource rather than an end-to-end
generative model, its retrieved seeds supported complete binder construction
and produced interface properties competitive with RFD3 at a substantial
fraction of the benchmark sites.

\clearpage

\begin{portraittableblock}
\centering
\begin{threeparttable}
\caption{
Paired binder-level comparison of the BindSeed-supported MaSIF-seed workflow
and RFD3 across 15 target sites. Entries are site-level means for five generated
candidates and report interface $\Delta G$, interface dSASA, packstat and shape
complementarity (SC).
}
\label{tab:bindseed_rfd3_benchmark}

\sffamily\fontsize{6pt}{6.9pt}\selectfont
\setlength{\tabcolsep}{0.2pt}
\renewcommand{\arraystretch}{1.08}

\sisetup{
    reset-text-series=false,
    text-series-to-math=true,
    detect-family=true,
    detect-weight=true
}

\begin{tabular*}{\linewidth}{@{\extracolsep{\fill}}l
S[table-format=-3.2] S[table-format=-3.2] S[table-format=-3.2]
S[table-format=4.2] S[table-format=4.2] S[table-format=-4.2]
S[table-format=1.3] S[table-format=1.3] S[table-format=-1.3]
S[table-format=1.3] S[table-format=1.3] S[table-format=-1.3]@{}}
\toprule
\multirow{2}{*}{Target site}
& \multicolumn{3}{c}{Interface $\Delta G$}
& \multicolumn{3}{c}{Interface dSASA}
& \multicolumn{3}{c}{Packstat}
& \multicolumn{3}{c}{SC} \\
\cmidrule(lr){2-4}\cmidrule(lr){5-7}\cmidrule(lr){8-10}\cmidrule(lr){11-13}
& {BindSeed} & {RFD3} & {$\Delta$}
& {BindSeed} & {RFD3} & {$\Delta$}
& {BindSeed} & {RFD3} & {$\Delta$}
& {BindSeed} & {RFD3} & {$\Delta$} \\
\midrule
P01589\_A\_site\_1 & -72.65 & -84.38 & -11.73 & 3113.74 & 2737.32 & {\bfseries -376.43} & 0.644 & 0.649 & 0.005 & 0.586 & 0.713 & 0.127 \\
P01730\_A\_site\_1 & -52.15 & -69.86 & -17.71 & 1973.92 & 2067.19 & 93.27 & 0.590 & 0.620 & 0.030 & 0.639 & 0.667 & 0.028 \\
P02708\_A\_site\_1 & -73.44 & -67.21 & {\bfseries 6.23} & 2670.60 & 2267.68 & {\bfseries -402.92} & 0.601 & 0.568 & {\bfseries -0.033} & 0.659 & 0.614 & {\bfseries -0.045} \\
P02708\_A\_site\_2 & -69.08 & -67.84 & {\bfseries 1.24} & 2574.68 & 2162.06 & {\bfseries -412.62} & 0.609 & 0.580 & {\bfseries -0.029} & 0.609 & 0.672 & 0.063 \\
P08887\_A\_site\_1 & -47.69 & -30.79 & {\bfseries 16.89} & 1716.92 & 1065.53 & {\bfseries -651.40} & 0.539 & 0.658 & 0.119 & 0.539 & 0.653 & 0.114 \\
P12830\_A\_site\_1 & -78.67 & -34.06 & {\bfseries 44.61} & 3176.52 & 1357.02 & {\bfseries -1819.50} & 0.643 & 0.512 & {\bfseries -0.131} & 0.616 & 0.547 & {\bfseries -0.069} \\
P14867\_A\_site\_1 & -100.05 & -108.26 & -8.21 & 3584.85 & 3266.71 & {\bfseries -318.14} & 0.605 & 0.603 & {\bfseries -0.002} & 0.662 & 0.633 & {\bfseries -0.029} \\
P14867\_A\_site\_2 & -56.24 & -84.63 & -28.39 & 2292.90 & 2713.13 & 420.22 & 0.580 & 0.659 & 0.079 & 0.618 & 0.671 & 0.053 \\
P17181\_A\_site\_1 & -24.70 & -22.33 & {\bfseries 2.36} & 978.78 & 899.64 & {\bfseries -79.14} & 0.367 & 0.382 & 0.015 & 0.402 & 0.413 & 0.011 \\
P35372\_A\_site\_1 & -19.99 & -120.06 & -100.07 & 886.00 & 3459.65 & 2573.65 & 0.239 & 0.587 & 0.348 & 0.255 & 0.645 & 0.390 \\
P46098\_A\_site\_1 & -72.57 & -75.38 & -2.81 & 2731.63 & 2535.47 & {\bfseries -196.16} & 0.542 & 0.560 & 0.018 & 0.640 & 0.673 & 0.033 \\
P46098\_A\_site\_2 & -79.69 & -105.45 & -25.77 & 2978.40 & 3090.11 & 111.71 & 0.595 & 0.604 & 0.008 & 0.643 & 0.676 & 0.033 \\
P48551\_A\_site\_1 & -57.64 & -66.89 & -9.24 & 2184.56 & 2492.32 & 307.76 & 0.606 & 0.496 & {\bfseries -0.111} & 0.623 & 0.511 & {\bfseries -0.113} \\
Q05586\_A\_site\_1 & -88.34 & -100.27 & -11.93 & 3222.08 & 2927.75 & {\bfseries -294.33} & 0.572 & 0.563 & {\bfseries -0.009} & 0.661 & 0.698 & 0.036 \\
Q05586\_A\_site\_2 & -80.89 & -66.43 & {\bfseries 14.46} & 2610.47 & 2133.55 & {\bfseries -476.92} & 0.588 & 0.612 & 0.024 & 0.611 & 0.615 & 0.004 \\
\bottomrule
\end{tabular*}

\begin{tablenotes}[flushleft]
\footnotesize
\setlength{\itemsep}{2pt}
\item[] Values represent the mean of five binder candidates generated for each
target site. ''BindSeed'' denotes the BindSeed-supported MaSIF-seed retrieval
and scaffold-grafting workflow.
\item[] Differences were calculated as
$\Delta=\mathrm{RFD3}-\mathrm{BindSeed}$.
A positive interface $\Delta G$ difference indicates that BindSeed produced a
more favorable, more negative interface energy. For dSASA, packstat, and SC,
a negative difference indicates that BindSeed produced the higher value.
\item[] Bold differences indicate cases in which the BindSeed-supported workflow had
the more favorable value. Interface dSASA is reported in \AA{}$^2$; packstat and SC
are dimensionless. SC, shape complementarity.
\end{tablenotes}

\end{threeparttable}
\end{portraittableblock}

\clearpage

\paragraph{Hybrid BindSeed--RFD3 design strategy.}
We next evaluated whether the performance of BindSeed-derived seeds could be
improved by replacing conventional scaffold grafting with RFD3-based
generative motif scaffolding. In the resulting Mix strategy, the
BindSeed-derived seed was retained as an interaction motif, whereas RFD3 was
used to generate the surrounding binder structure.

As detailed by target site in Table~\ref{tab:mix_rfd3_benchmark}, the Mix
strategy produced a more favorable interface $\Delta G$ than
standalone RFD3 at 12 of 15 target sites (80.0\%) and a larger interface dSASA
at 11 of 15 sites (73.3\%). It also achieved a higher interface packstat at
7 of 15 sites and a higher SC value at 10 of 15 sites.

These results indicate that BindSeed-derived motifs can support favorable
binder--target interactions when embedded through generative motif
scaffolding. The improvement over conventional grafting is consistent with
the interpretation that limited scaffold diversity represents an important
constraint of the original MaSIF-seed workflow.

\clearpage

\begin{portraittableblock}
\centering
\begin{threeparttable}
\caption{
Paired binder-level comparison of the hybrid BindSeed--RFD3 strategy
(Mix) and standalone RFD3 across 15 target sites. Entries are site-level means
for five generated candidates and report interface $\Delta G$, interface dSASA,
packstat and shape complementarity (SC).
}
\label{tab:mix_rfd3_benchmark}

\sffamily\fontsize{6pt}{6.9pt}\selectfont
\setlength{\tabcolsep}{0.8pt}
\renewcommand{\arraystretch}{1.08}

\sisetup{
    reset-text-series=false,
    text-series-to-math=true,
    detect-family=true,
    detect-weight=true
}

\begin{tabular*}{\linewidth}{@{\extracolsep{\fill}}l
S[table-format=-3.2] S[table-format=-3.2] S[table-format=-3.2]
S[table-format=4.2] S[table-format=4.2] S[table-format=-4.2]
S[table-format=1.4] S[table-format=1.4] S[table-format=-1.4]
S[table-format=1.4] S[table-format=1.4] S[table-format=-1.4]@{}}
\toprule
\multirow{2}{*}{Target site}
& \multicolumn{3}{c}{Interface $\Delta G$}
& \multicolumn{3}{c}{Interface dSASA}
& \multicolumn{3}{c}{Packstat}
& \multicolumn{3}{c}{SC} \\
\cmidrule(lr){2-4}\cmidrule(lr){5-7}\cmidrule(lr){8-10}\cmidrule(lr){11-13}
& {Mix} & {RFD3} & {$\Delta$}
& {Mix} & {RFD3} & {$\Delta$}
& {Mix} & {RFD3} & {$\Delta$}
& {Mix} & {RFD3} & {$\Delta$} \\
\midrule
P01589\_A\_site\_1 & -107.18 & -84.38 & {\bfseries 22.80} & 3446.94 & 2737.32 & {\bfseries -709.62} & 0.6599 & 0.6485 & {\bfseries -0.0114} & 0.7245 & 0.7127 & {\bfseries -0.0118} \\
P01730\_A\_site\_1 & -86.69 & -69.86 & {\bfseries 16.82} & 2996.00 & 2067.19 & {\bfseries -928.82} & 0.6183 & 0.6196 & 0.0013 & 0.6976 & 0.6673 & {\bfseries -0.0303} \\
P02708\_A\_site\_1 & -118.70 & -67.21 & {\bfseries 51.48} & 3688.97 & 2267.68 & {\bfseries -1421.28} & 0.6036 & 0.5679 & {\bfseries -0.0357} & 0.7006 & 0.6142 & {\bfseries -0.0864} \\
P02708\_A\_site\_2 & -74.42 & -67.84 & {\bfseries 6.58} & 2543.23 & 2162.06 & {\bfseries -381.16} & 0.6186 & 0.5800 & {\bfseries -0.0386} & 0.6581 & 0.6723 & 0.0142 \\
P08887\_A\_site\_1 & -69.24 & -30.79 & {\bfseries 38.45} & 2357.30 & 1065.53 & {\bfseries -1291.77} & 0.6835 & 0.6578 & {\bfseries -0.0257} & 0.6642 & 0.6526 & {\bfseries -0.0116} \\
P12830\_A\_site\_1 & -62.77 & -34.06 & {\bfseries 28.71} & 2004.25 & 1357.02 & {\bfseries -647.23} & 0.3995 & 0.5119 & 0.1124 & 0.4393 & 0.5471 & 0.1078 \\
P14867\_A\_site\_1 & -93.98 & -108.26 & -14.28 & 2970.09 & 3266.71 & 296.62 & 0.6044 & 0.6028 & {\bfseries -0.0016} & 0.6706 & 0.6332 & {\bfseries -0.0374} \\
P14867\_A\_site\_2 & -90.38 & -84.63 & {\bfseries 5.75} & 3149.51 & 2713.13 & {\bfseries -436.38} & 0.5958 & 0.6589 & 0.0631 & 0.6716 & 0.6710 & {\bfseries -0.0006} \\
P17181\_A\_site\_1 & -37.16 & -22.33 & {\bfseries 14.82} & 1198.61 & 899.64 & {\bfseries -298.97} & 0.2596 & 0.3817 & 0.1221 & 0.2698 & 0.4131 & 0.1433 \\
P35372\_A\_site\_1 & -130.92 & -120.06 & {\bfseries 10.85} & 4420.82 & 3459.65 & {\bfseries -961.17} & 0.5328 & 0.5867 & 0.0539 & 0.6788 & 0.6449 & {\bfseries -0.0339} \\
P46098\_A\_site\_1 & -90.94 & -75.38 & {\bfseries 15.56} & 3241.22 & 2535.47 & {\bfseries -705.75} & 0.6131 & 0.5600 & {\bfseries -0.0531} & 0.6461 & 0.6729 & 0.0268 \\
P46098\_A\_site\_2 & -97.66 & -105.45 & -7.79 & 2911.36 & 3090.11 & 178.75 & 0.5974 & 0.6037 & 0.0063 & 0.7025 & 0.6762 & {\bfseries -0.0263} \\
P48551\_A\_site\_1 & -2.28 & -66.89 & -64.60 & 78.75 & 2492.32 & 2413.58 & 0.1199 & 0.4955 & 0.3756 & 0.1599 & 0.5105 & 0.3506 \\
Q05586\_A\_site\_1 & -150.22 & -100.27 & {\bfseries 49.95} & 4587.21 & 2927.75 & {\bfseries -1659.46} & 0.5665 & 0.5632 & {\bfseries -0.0033} & 0.6981 & 0.6976 & {\bfseries -0.0005} \\
Q05586\_A\_site\_2 & -70.46 & -66.43 & {\bfseries 4.03} & 2049.77 & 2133.55 & 83.78 & 0.6078 & 0.6119 & 0.0041 & 0.6978 & 0.6151 & {\bfseries -0.0827} \\
\bottomrule
\end{tabular*}

\begin{tablenotes}[flushleft]
\footnotesize
\setlength{\itemsep}{2pt}
\item[] Values represent the mean of five binder candidates generated for each
target site. The Mix strategy combines BindSeed-based complementary seed
retrieval with RFD3-based motif scaffolding, whereas RFD3 denotes the
standalone generative design workflow.
\item[] Differences were calculated as
$\Delta=\mathrm{RFD3}-\mathrm{Mix}$.
A positive interface $\Delta G$ difference indicates that Mix produced a more
favorable, more negative interface energy. For dSASA, packstat, and SC, a
negative difference indicates that Mix produced the higher value.
\item[] Bold differences indicate cases in which the Mix strategy had the more
favorable value. Interface dSASA is reported in \AA{}$^2$; packstat and SC are dimensionless.
SC, shape complementarity.
\end{tablenotes}

\end{threeparttable}
\end{portraittableblock}

\clearpage

Across the computational benchmarks, BindSeed supported a complete
MaSIF-seed-style workflow and provided interaction motifs for both
conventional grafting and generative scaffolding. Relative to standalone
RFD3, the conventional BindSeed-supported workflow was more favorable at 6 of
15 sites for interface $\Delta G$, 10 sites for dSASA, 6 sites for packstat
and 4 sites for SC. The hybrid Mix strategy increased these counts to 12, 11,
7 and 10 sites, respectively (Fig.~\ref{fig:drylab_benchmark}d). These are
descriptive dry-lab comparisons rather than measurements of binding or
biological activity.

\begin{portraitfigureblock}
\centering
\includegraphics[width=\textwidth]{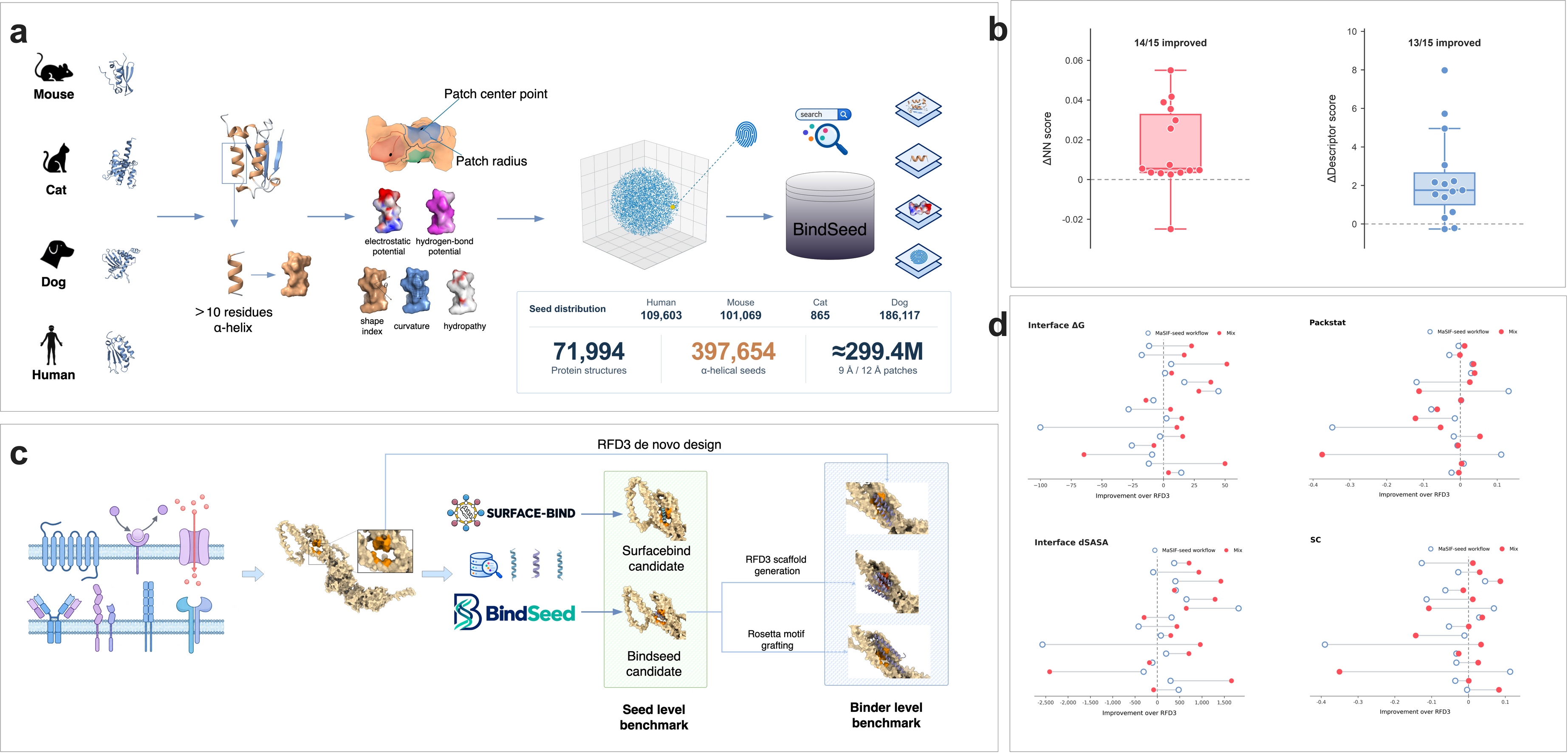}
\caption{\textbf{Construction and computational evaluation of BindSeed.}
\textbf{a,} Structures from human, mouse, cat and dog are processed into
$\alpha$-helical seeds, physicochemical surface patches and searchable
fingerprints. The resource contains 71,994 structures, 397,654 seeds and
299,358,705 patches at each of the 9-\AA{} and 12-\AA{} radii.
\textbf{b,} Paired differences in neural-network (NN) and descriptor scores,
calculated as BindSeed minus SURFACE-Bind for 15 matched target sites. Points
represent individual sites, boxplots summarize their distributions and dashed
lines mark zero; positive values favor BindSeed. BindSeed had the higher value
at 14 of 15 sites for NN score and 13 of 15 sites for descriptor score.
\textbf{c,} Schematic of the paired evaluation, comprising seed-level
comparison with SURFACE-Bind and binder-level comparison of conventional
BindSeed-supported grafting and hybrid BindSeed--RFD3 motif scaffolding (Mix)
with standalone RFD3. \textbf{d,} Site-level interface metrics for the
BindSeed-supported MaSIF-seed workflow (open blue circles) and Mix (filled red
circles), each compared with standalone RFD3. Each point represents the mean
of five candidates at one target site ($n=15$), and horizontal lines connect
the two BindSeed-based workflows at the same site. Differences are oriented so
that positive values favor the indicated BindSeed-based workflow: RFD3 minus
method for interface $\Delta G$, and method minus RFD3 for dSASA, packstat and
SC. dSASA, change in solvent-accessible surface area on complex formation; SC,
shape complementarity.}
\label{fig:drylab_benchmark}
\end{portraitfigureblock}

\FloatBarrier

\subsection{Expression and target-binding screening of designed candidates}

To assess whether the \textit{de novo}-designed protein binders could be
experimentally expressed and bind their intended targets, we evaluated three
panels of candidates targeting TrkA strain~1, TrkA strain~2 and IL-31.
Representative complex models showed predominantly $\alpha$-helical binders
positioned against localized surface regions of the corresponding targets,
illustrating the proposed binding orientations and putative interaction
footprints (Fig.~\ref{fig:experimental_validation}a). The two TrkA sequences
exhibited extensive conservation across the aligned region while retaining
several amino acid substitutions (Fig.~\ref{fig:experimental_validation}j).
The two TrkA targets were assessed separately in the subsequent expression and
binding experiments.

Thirty candidates were tested for each target. Expression was detected for all
candidates in all three panels, corresponding to an overall expression success
rate of 100\% (90/90). Binding screening identified 24 of 30 positive candidates
against TrkA strain~1, 22 of 30 against TrkA strain~2 and 25 of 30 against
IL-31, giving target-specific hit rates of 80.0\%, 73.3\% and 83.3\%,
respectively (Fig.~\ref{fig:experimental_validation}b). Across the three target
panels, 71 of the 90 tested candidates exhibited detectable binding, yielding
an overall binding hit rate of 78.9\%. These results established experimental
expression and target binding for the majority of the tested designs across all
three targets.

\subsection{Biophysical characterization of selected TrkA binders}

Four TrkA-binding candidates---dTrB1\_7, dTrB1\_8, cTrB2\_16 and
cTrB2\_29---were further characterized to quantify their binding affinities.
Measurements were performed at concentrations of 125, 250, 500 and 1,000~nM.
All four candidates showed concentration-dependent binding responses, with
increasing signals during the association phase and declining signals during
the subsequent dissociation phase (Fig.~\ref{fig:experimental_validation}c).

The equilibrium dissociation constants ($K_{\mathrm{D}}$) were 647~nM for
dTrB1\_7, 296~nM for dTrB1\_8, 375~nM for cTrB2\_16 and 247~nM for
cTrB2\_29. Within the respective target groups, dTrB1\_8 and cTrB2\_29 had
lower measured $K_{\mathrm{D}}$ values than dTrB1\_7 and cTrB2\_16. Thus, all
four selected candidates demonstrated submicromolar binding affinities,
extending the initial screening results with quantitative measurements of
target engagement.

\subsection{Cellular binding and interference with NGF engagement}

To examine binding in a cellular context, the four candidates were evaluated
by flow cytometry using cells expressing the corresponding TrkA targets.
dTrB1\_7 and dTrB1\_8 were assessed using the TrkA strain~1 cell line, whereas
cTrB2\_16 and cTrB2\_29 were assessed using the TrkA strain~2 cell line. Each
candidate produced increased binder-associated fluorescence relative to its
corresponding negative control (Fig.~\ref{fig:experimental_validation}d),
supporting binding to the TrkA-expressing cells under the assay conditions.

We next examined whether the presence of the binders affected NGF-associated
binding signals. For each candidate, NGF-associated fluorescence was compared
between conditions with and without binder. The addition of dTrB1\_7,
dTrB1\_8, cTrB2\_16 or cTrB2\_29 reduced the NGF-associated signal relative to
the corresponding NGF-only condition (Fig.~\ref{fig:experimental_validation}e).
This reduction was observed in both TrkA cell-line settings. Together with the
biophysical and cellular binding measurements, these observations are
consistent with interference with NGF engagement of cell-associated TrkA.

\subsection{Cellular evaluation of sfGn\_31 and sfGn\_41}

The candidates sfGn\_31 and sfGn\_41 were characterized in additional
concentration-response and cellular assays. Both candidates showed
concentration-dependent increases in absorbance at 450~nm, with the responses
approaching a plateau at the upper end of the tested concentration range. Their
curves followed broadly similar profiles across the measured range
(Fig.~\ref{fig:experimental_validation}f).

Cell-viability measurements showed reduced relative viability at higher
concentrations of both candidates. The half-maximal cytotoxic concentrations
($CC_{50}$) were 737.9~$\mu$g/mL for sfGn\_31 and 284.4~$\mu$g/mL for
sfGn\_41 (Fig.~\ref{fig:experimental_validation}g). Accordingly, sfGn\_31 had
an approximately 2.6-fold higher $CC_{50}$ than sfGn\_41 under the tested
conditions, indicating different cytotoxicity profiles in this assay.

The candidates were subsequently assessed in the virus assay using the AF488
signal-area ratio as the readout. Across the tested doses of
1.5625--100~$\mu$g, both sfGn\_31 and sfGn\_41 were associated with lower
signal-area ratios than the virus-only control
(Fig.~\ref{fig:experimental_validation}h). For sfGn\_31, increasing treatment
doses were generally accompanied by decreasing signal-area ratios. For
sfGn\_41, lower ratios were observed across the tested conditions, although the
response did not follow a clear monotonic dose-dependent pattern.
Representative fluorescence images of the virus-only control and the two
binder-treated groups are presented in Fig.~\ref{fig:experimental_validation}i.

\begin{portraitfigureblock}
\centering
\includegraphics[width=\textwidth,height=0.62\textheight,keepaspectratio]{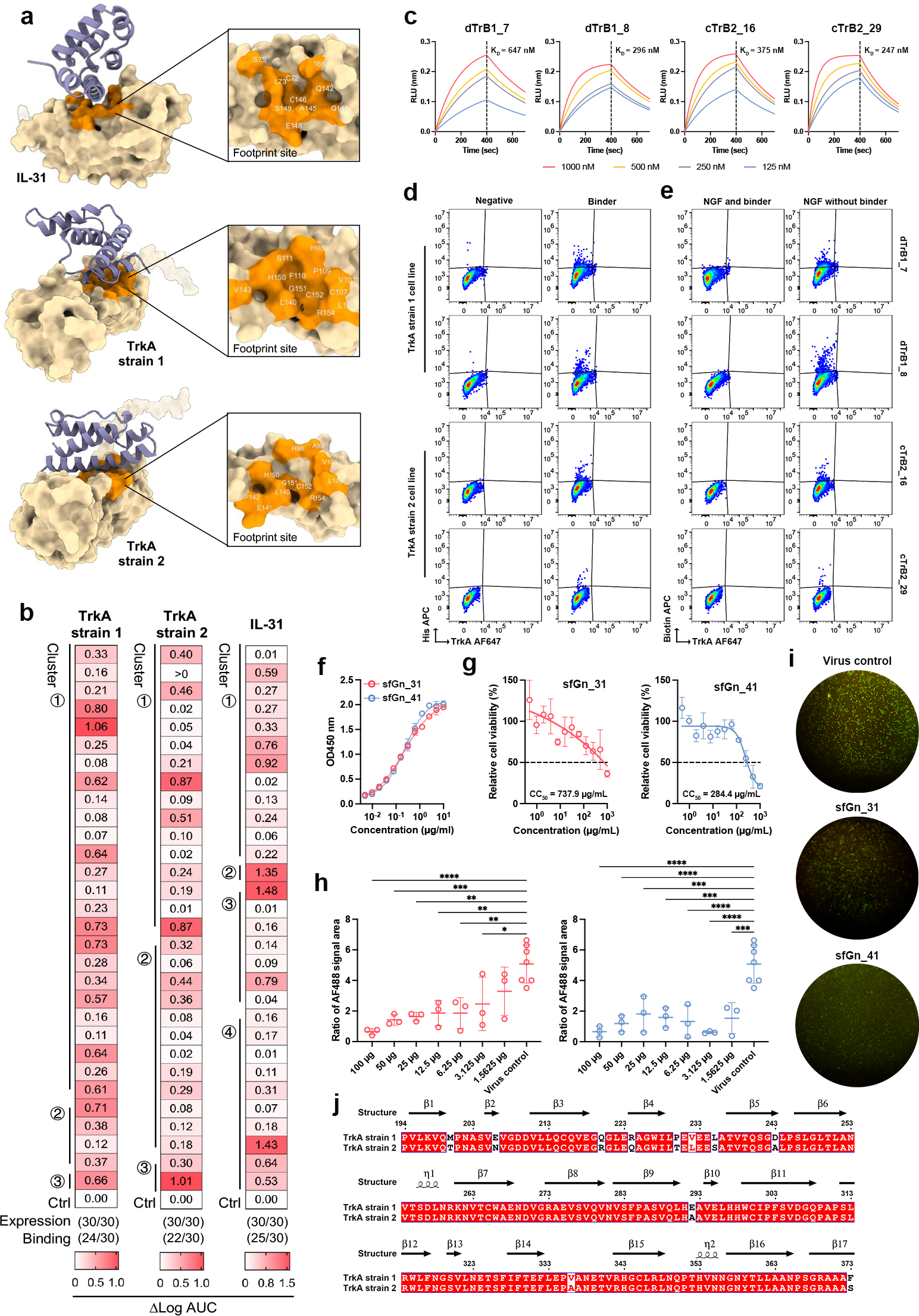}
\caption{\textbf{Experimental validation of designed protein binders.}
\textbf{a,} Predicted complexes and interaction footprints for TrkA strain~1,
TrkA strain~2 and IL-31. \textbf{b,} Expression and target-binding screens for
30 candidates per target. Cells report $\Delta$Log AUC, with deeper red
indicating larger values; the numbers of expressed and binding-positive
candidates are shown below each target panel. \textbf{c,}
Concentration-dependent binding responses at 125, 250, 500 and 1,000~nM and
the annotated $K_{\mathrm{D}}$ values for four selected TrkA binders.
\textbf{d,} Flow-cytometry profiles comparing binder-treated cells with the
corresponding negative controls. \textbf{e,} NGF-associated signals measured
with and without each selected binder. \textbf{f,} OD450 concentration-response
curves for sfGn\_31 (red) and sfGn\_41 (blue). \textbf{g,} Relative cell
viability and fitted $CC_{50}$ values for sfGn\_31 and sfGn\_41. \textbf{h,}
AF488 signal-area ratios across binder doses and the virus-only control; points,
error bars and horizontal comparison bars reproduce the uncertainty and
significance annotations in the supplied dataset. \textbf{i,} Representative fluorescence fields for the virus-only
control and binder-treated groups. \textbf{j,} Sequence alignment of the two
TrkA targets.}
\label{fig:experimental_validation}
\end{portraitfigureblock}

\FloatBarrier

\subsection{Agentic platform and the BindSeed design workflow}

The agentic platform exposes the BindSeed cross-species seed atlas through a
governed scientific execution system that connects a natural-language research
objective to a traceable result (Fig.~\ref{fig:system_architecture}). At the highest level,
the user supplies a target-design task through the chat interface. The
orchestration layer coordinates registered scientific tools under explicit
governance and validation, and the platform returns a result card containing
the verified outputs of the run (Fig.~\ref{fig:system_architecture}a). This
input--execution--output organization separates scientific task specification
from the software and data operations needed to execute it.

The internal execution path contains three connected stages
(Fig.~\ref{fig:system_architecture}b). First, request parsing converts the
natural-language objective into a structured task, after which context
compilation assembles the required inputs, dependencies, skills and
constraints. Second, the compiled plan is connected to the relevant execution
resources, including compute, databases and notebooks. Third, tool calls and
their outputs are adapted into versioned artifacts, checked against the current
task state and recorded with provenance. Validation outcomes are returned to
the orchestration layer, allowing incomplete or inconsistent outputs to be
replanned or re-executed before release.

Four agent roles divide these responsibilities
(Fig.~\ref{fig:system_architecture}c). The planning agent decomposes the
objective and maintains the dependency graph; the analysis agent assembles the
scientific context required for each decision; the tool agent invokes
registered computational and data resources and adapts their outputs; and the
validation agent checks outputs and organizes the supporting evidence. The
shared skill registry and Work ID shown alongside these roles support capability
registration, resource management and traceability. For an individual run, the
Work ID links the plan, tool calls, logs, checkpoints, artifacts and validation
state, providing the unit through which a design result can be traced back to
the workflow that produced it.

In practical use, the platform instantiates the BindSeed design workflow from
a specified target and design objective. This workflow comprises target preparation, surface-site
selection, molecular-surface mapping, cross-species seed retrieval and
alignment, candidate filtering, binder construction, complex evaluation and
ranking using the registered tools described above. Intermediate structures,
scores and validation records remain available for review, and the user can
inspect the ranked candidates before selecting designs for experimental
evaluation. The system thus supports two complementary interaction modes: a
request-driven mode for executing the complete registered workflow and a
review mode in which users inspect intermediate artifacts and validated
outputs before the next decision (Fig.~\ref{fig:agentic_platform}b).

Relative to the conventional sequence shown in
Fig.~\ref{fig:agentic_platform}a, this organization consolidates environment
configuration, access to the precomputed seed resource, tool execution,
validation and provenance capture into one request-to-result path. It does not
eliminate scientific oversight: target specification, review of intermediate
evidence and selection of experimental candidates remain user-controlled.
User configuration and learning time were not prospectively measured, so the
current evidence supports workflow consolidation and traceability but not a
numerical estimate of time saved.

\begin{portraitfigureblock}
\centering
\includegraphics[width=\textwidth,trim=0 0 0 32,clip]{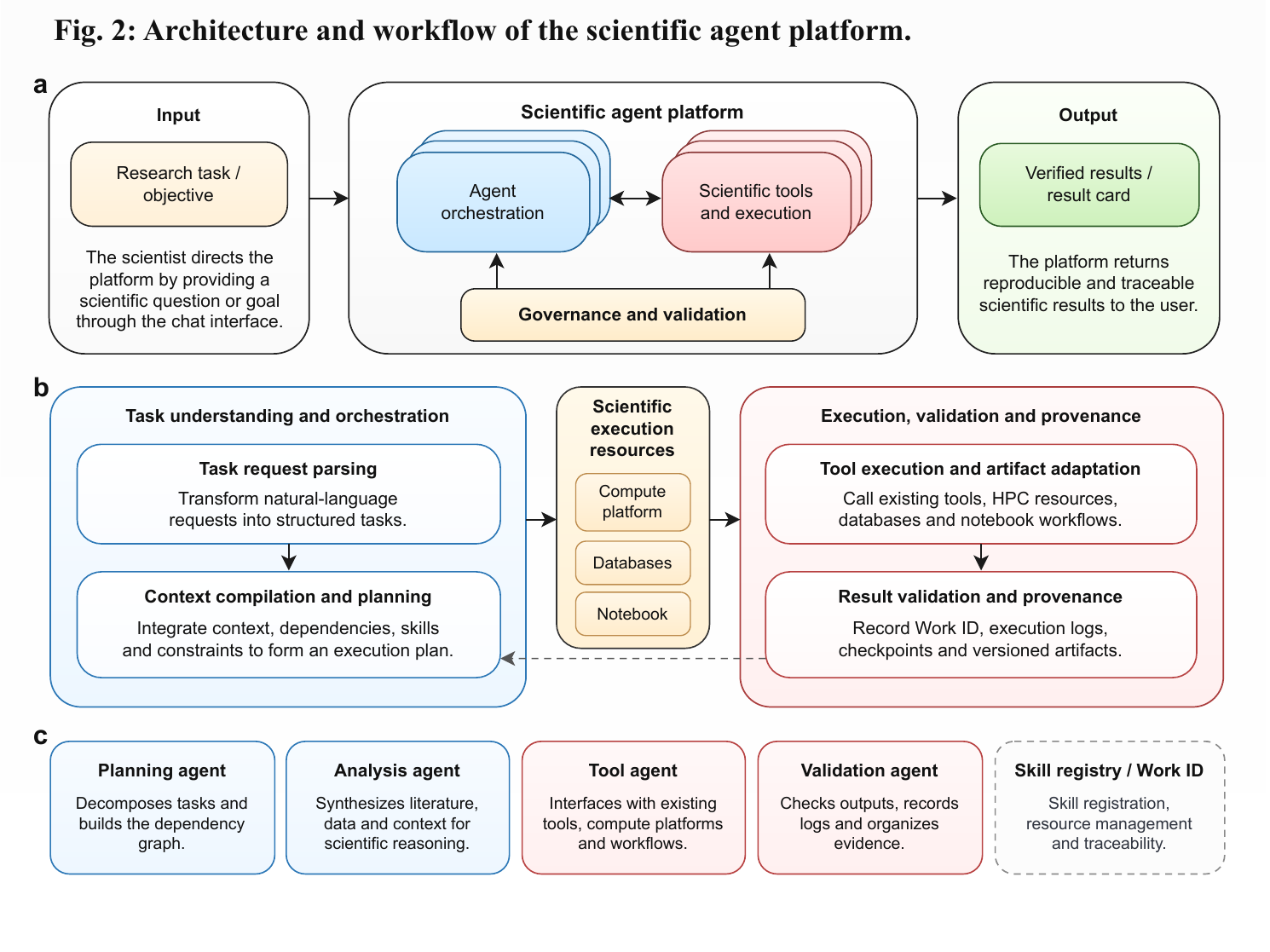}
\caption{\textbf{Architecture and workflow of the BindSeed scientific-agent platform.} \textbf{a,} A research objective enters the orchestration layer, which coordinates scientific tools under governance and validation before returning a traceable result card. \textbf{b,} Request parsing and context compilation connect compute, databases and notebooks to tool execution, artifact adaptation, provenance capture and feedback. \textbf{c,} Planning, analysis, tool and validation agent roles are shown together with shared skill-registry and Work-ID services for capability registration, resource management and traceability.}
\label{fig:system_architecture}
\end{portraitfigureblock}

\FloatBarrier

\section{Discussion}\label{sec12}

The principal contribution of BindSeed is to convert molecular-surface seed
retrieval from a database-construction task into a reusable research resource.
MaSIF and MaSIF-seed established that local surface geometry and chemistry can
be encoded as fingerprints and used to identify complementary interaction
motifs \citep{gainza2020masif,gainza2023masifseed}. In practice, however, each
new deployment still requires substantial preprocessing, surface generation,
feature calculation and fingerprint indexing before a target can be queried.
By providing 397,654 precomputed $\alpha$-helical fragments from 71,994
structures across four mammalian species, BindSeed separates construction of
the searchable seed space from its use in an individual design campaign. This
separation should make MaSIF-based design more accessible to experimental
groups and enables the same versioned resource to be reused across targets,
projects and computational workflows.

The cross-species organization is important because surface complementarity
is a local structural property and need not be restricted to fragments derived
from the target species. Searching human, mouse, cat and dog proteins within a
common fingerprint space broadens the interaction-motif pool while retaining
the provenance of every retrieved fragment. The current benchmarks support the
utility of this strategy: BindSeed yielded higher neural-network and descriptor
scores than SURFACE-Bind for most matched sites, and BindSeed-derived motifs
could be carried into full-length binder construction. These results establish
resource-level retrieval and design feasibility rather than universal
superiority of a single downstream design algorithm. In particular,
conventional grafting and standalone RFD3 showed different strengths across
interface metrics, whereas retaining a surface-matched seed during RFD3
scaffolding improved several predicted interface properties. Thus,
surface-derived motifs and generative scaffolding appear to provide
complementary constraints: the former supplies an interpretable interaction
hypothesis, and the latter expands the structural context in which that motif
can be realized.

The experimental results provide an initial bridge between resource retrieval
and physical target engagement. Most of the 90 designs were expressed and
showed detectable target binding, and four selected TrkA binders had
submicromolar measured affinities. Cellular binding and the observed changes in
NGF-associated fluorescence further indicate that selected designs can engage
cell-associated targets. These experiments are encouraging, but they do not
yet define the general success rate of the resource across target classes.
Prospective testing on a larger set of structurally and functionally distinct
targets, together with orthogonal affinity measurements, specificity panels
and independent replication, will be required to determine when a retrieved
surface seed is most likely to yield a functional binder.

The second contribution is the agentic platform that makes the BindSeed
workflow executable as a governed sequence rather than a collection of manual
software operations. The distinction between platform and workflow is central
to this design. The workflow specifies the scientific procedure---target
preparation, surface mapping, seed retrieval, alignment, binder construction
and evaluation---whereas the platform manages task decomposition, tool access,
validation, provenance and user review. This separation allows the scientific
workflow to be inspected and revised without conflating domain decisions with
the orchestration mechanism. It also provides a practical model for agentic
binder design in which language-model reasoning coordinates registered tools
but does not replace structural scoring, experimental evidence or expert
judgement. Retaining intermediate structures, scores, tool calls and validation
states is particularly important for distinguishing an auditable scientific
workflow from an opaque request-to-sequence generator.

The present study does not yet constitute a quantitative evaluation of the
agentic platform itself. Configuration time, learning time, task-completion
rate, failure recovery and agreement with expert decisions were not measured
prospectively. Future platform studies should therefore use versioned model and
tool configurations, predefined validation and retry criteria, and benchmark
tasks with expert-authored reference outputs. Controlled user studies could
then test whether the platform reduces setup burden or improves reproducibility
for users with different levels of computational experience. Such evaluation
will also be needed to determine which decisions can be automated safely and
which should remain explicit human checkpoints.

Several extensions could broaden the scientific scope of BindSeed. The current
atlas is taxonomically and numerically unbalanced and is restricted to
$\alpha$-helical fragments; expanding species coverage and incorporating
$\beta$-strand, loop and discontinuous surface motifs would increase the
accessible interaction space. Resource updates should include redundancy
control, structural-confidence annotations and versioned provenance so that
changes in coverage can be separated from changes in retrieval or generation
models. On the design side, larger held-out benchmarks and ablation studies are
needed to resolve the respective contributions of seed selection, alignment,
grafting, generative scaffolding and downstream refinement. Finally, coupling
the traceable workflow to iterative experimental feedback could support
closed-loop improvement while preserving the evidence chain for each design.
Together, these developments would advance BindSeed from a cross-species seed
atlas with automated execution toward a general, testable infrastructure for
molecular-surface-guided protein design.

\section{Conclusion}\label{sec13}

Our primary contribution is BindSeed, a reusable cross-species resource that
converts MaSIF seed retrieval from a database-construction task into a direct
design operation. The current atlas comprises 71,994 structures and 397,654
precomputed $\alpha$-helical seeds from human, mouse, cat and dog. Across 15
matched target sites, BindSeed achieved higher neural-network and descriptor
scores than SURFACE-Bind at 14 and 13 sites, respectively. At binder level,
BindSeed-supported grafting produced larger predicted buried interfaces than
standalone RFD3 at 10 of 15 sites. Retaining the retrieved motifs during RFD3
scaffolding further yielded more favorable predicted interface energies at 12
sites and larger buried interfaces at 11 sites. These results support the use
of surface-derived seeds both as directly grafted interaction motifs and as
interpretable constraints for generative binder design.

Our second contribution is an agentic platform that makes the BindSeed design
workflow executable through a governed and traceable request-to-result path.
The platform coordinates target preparation, molecular-surface mapping, seed
retrieval, binder construction and computational evaluation while retaining
the associated structures, scores, tool records and validation states. By
separating this orchestration layer from the scientific workflow, the system
supports automation without obscuring the domain-specific procedure or the
points at which expert review remains necessary.

Finally, experimental evaluation connected the resource and workflow to
physical target engagement. Expression was detected for all 90 tested designs,
and 71 candidates bound their intended TrkA or IL-31 targets, corresponding to
an overall binding hit rate of 78.9\%. Four selected TrkA binders exhibited
submicromolar affinities, with measured $K_{\mathrm{D}}$ values of
247--647~nM, and bound the corresponding TrkA-expressing cells. Their effects
on NGF-associated fluorescence were consistent with interference with NGF
engagement. Additional cellular assays associated sfGn\_31 and sfGn\_41 with
lower AF488 signal-area ratios than the virus-only control across the tested
doses. Together, these findings establish an initial resource-to-experiment
validation of BindSeed while motivating broader target panels, orthogonal
functional assays and prospective evaluation of the agentic platform.

\section{Methods}\label{sec11}

\subsection{Construction of the cross-species BindSeed resource}

The overall construction of BindSeed comprised four steps: structure collection and standardized preprocessing, extraction of $\alpha$-helical fragments, calculation of molecular surfaces and surface features, and precomputation of MaSIF-compatible patches and fingerprints.

We used reference proteomes from four mammalian species as input, including human (\textit{Homo sapiens}), mouse (\textit{Mus musculus}), cat (\textit{Felis catus}), and dog (\textit{Canis lupus familiaris}). Predicted structure models were first downloaded from the AlphaFold Protein Structure Database \citep{varadi2024afdb}. For human proteins, experimentally determined structures available in the Protein Data Bank were further incorporated \citep{berman2000pdb}. All structures were uniformly stored in PDB format and subjected to file-name standardization, directory organization, and the removal of duplicate and anomalous entries, resulting in a standardized structural collection for downstream analysis.

To ensure chemical consistency across structures from diverse sources, original hydrogen records were removed, and structures were systematically protonated and optimized using Reduce to correct side-chain conformations and relevant protonation states \citep{word1999reduce}. Secondary structures were subsequently annotated using DSSP \citep{kabsch1983dssp}. Sequence-contiguous $\alpha$-helical segments exceeding 10 residues were extracted as candidate seeds to exclude potentially unstable short helices while ensuring sufficient length for downstream surface modeling and feature encoding. Each qualifying fragment was then archived as an independent PDB file.

For the extracted $\alpha$-helical fragments, solvent-excluded molecular surface generation, vertex feature calculation, local patch extraction and MaSIF fingerprint precomputation followed the treatment of the target protein described in Section~\ref{5.1masif_workflow}.

At the data level, BindSeed ultimately retains the source protein structures, individual $\alpha$-helical fragments, corresponding surface meshes, and precomputed fingerprint files, with cross-level relationships established through a unified naming scheme. The resulting resource constitutes a precomputed $\alpha$-helical seed space spanning four mammalian proteomes and can be directly used in MaSIF-based workflows.

\subsection{Construction of the agentic platform}\label{methods:agentic_system}

The agentic platform and the BindSeed design workflow were implemented as
linked but distinct methodological components. The platform provided
natural-language task intake, orchestration, access to registered tools,
validation and provenance capture, whereas the workflow defined the
domain-specific sequence for molecular-surface processing, seed retrieval,
binder construction and interface evaluation. The platform was constructed as
a governed orchestration system that translated a research objective into an
executable and traceable task plan (Fig.~\ref{fig:system_architecture}). Each request was first parsed into a
scientific task, required inputs, constraints and expected outputs. The
orchestration layer then compiled a working context containing task
dependencies, available skills and the scientific resources required for the
run. This separation kept task specification distinct from execution and
allowed the platform state to be reviewed before scientific tools were
invoked.

Execution followed an iterative plan--execute--validate loop. Registered tool
interfaces connected the orchestration layer to compute, database and notebook
resources. Tool outputs were adapted into versioned artifacts and passed to a
validation stage, where their completeness and consistency with the current
task state were checked. Validation outcomes were returned to the planning
layer as feedback for replanning or retry when required. Each run was
associated with a Work ID and retained the execution plan, tool calls, logs,
checkpoints and generated artifacts to preserve provenance.

Functional responsibilities were divided among planning, analysis, tool and
validation agents (Fig.~\ref{fig:system_architecture}c). The planning agent
decomposed the objective and maintained task dependencies; the analysis agent
assembled scientific context; the tool agent invoked registered resources and
adapted their outputs; and the validation agent checked the resulting evidence
before release. Agents accessed capabilities through a shared skill registry,
whereas the Work ID linked agent decisions and artifacts across the complete
design run. Thus, the platform governed how a run was planned, executed,
validated and recorded, but did not replace or redefine the domain-specific
design procedure. The BindSeed workflow supplied the scientific steps invoked
by the platform and is described below.

\subsection{BindSeed design workflow for MaSIF-based seed retrieval and binder construction}\label{5.1masif_workflow}

The BindSeed design workflow was defined as the domain-specific sequence of
target-surface representation, binding-site selection, complementary seed
retrieval, rigid-body registration, post-alignment scoring and full-length
binder construction. The workflow specifies the scientific operations and the
inputs and outputs of each stage; the agentic platform supplies the surrounding
task orchestration, tool invocation, validation and provenance services. When
the workflow was executed through the platform, its computational stages were
invoked through registered tool interfaces and the resulting structures,
scores and validation records were associated with the run-specific Work ID.
The scientific procedures and parameters used at each stage are detailed
below.

\subsubsection{Molecular surface representation using MaSIF}

MaSIF (molecular surface interaction fingerprinting) is a geometric deep-learning framework for analyzing protein molecular surfaces \citep{gainza2020masif}. In this framework, the solvent-excluded surface of a protein is represented as a triangular mesh, and local molecular surface patches are extracted around individual surface vertices. Each patch encodes local geometric shape together with physicochemical properties relevant to protein interactions, including hydropathy, electrostatic potential, and hydrogen-bonding features. These local features are subsequently processed by a neural network and mapped to fixed-length molecular surface fingerprints. The resulting fingerprints provide a unified representation of the local geometric and physicochemical properties associated with molecular recognition, thereby enabling comparison, matching, and retrieval across different protein surface regions.

Within the MaSIF framework, MaSIF-site is used to identify potential protein--protein interaction regions on a protein surface by assigning an interface-propensity score to each surface point. MaSIF-search uses the learned molecular surface fingerprints to retrieve local regions with similar or complementary surface properties. Building on this framework, MaSIF-seed applies molecular surface matching to protein binder design by retrieving short protein fragments that are complementary to a target binding site and using them as interfacial structural motifs for subsequent full-length binder construction \citep{gainza2023masifseed}.

\subsubsection{MaSIF-seed-based protein binder design}
In the MaSIF-seed-search workflow, the target protein's continuous solvent-excluded surface is first computed and discretized into a triangular mesh. Each surface vertex is then assigned precomputed geometric features (shape index and distance-dependent curvature) and chemical features (hydropathy, continuum electrostatics, and free electrons/protons). Then the surface is decomposed into overlapping radial patches using geodesic distances. The patch radius varies by computational task: MaSIF-site employs a 9~\AA{} radius for binding-site prediction, whereas MaSIF-search uses a 12~\AA{} radius for interface retrieval to ensure adequate coverage of the buried surface area typical of native interface cores.

Following patch extraction, the vertex features of the local patches are initially processed by the MaSIF-site network. This network outputs a predicted interface-propensity score for each patch center vertex, evaluating the probability of the corresponding surface region participating in protein-protein interactions (PPIs). For the identified target binding sites, these regional features are subsequently fed into the MaSIF-search network to generate surface fingerprints. To reformulate the complementary retrieval task as a similarity search within the high-dimensional fingerprint space, all input features except hydropathy are multiplied by $-1$ prior to network processing. This process ultimately yields an $80$-dimensional target descriptor vector fingerprint.

To acquire candidate seeds with binding potential to the target, high-throughput retrieval is executed by calculating the Euclidean distance between the target fingerprint and the seed fingerprints stored in the BindSeed database. This step rapidly screens and isolates candidate seeds that fall below a predefined distance threshold (default $<1.7$). Subsequently, utilizing the random sample consensus (RANSAC) algorithm, the candidate seeds undergo rigid-body registration with the target in three-dimensional space based on vertex feature correspondences. Finally, the spatially aligned complexes are subjected to a secondary evaluation using the Interface Post-Alignment (IPA) scoring network.

The highest-ranking and geometrically compatible $\alpha$-helical seeds were used as interfacial motifs for full-length binder construction. Because isolated seeds generally cannot form stable and independently folded proteins, their backbone conformations were grafted onto geometrically compatible protein scaffolds while preserving, as much as possible, their positions and orientations relative to the target protein. Following seed grafting, the candidate binders were further optimized to improve scaffold stability, seed--scaffold compatibility, and binder--target interface quality, ultimately yielding complete protein binder designs.

\subsection{Seed-level benchmark dataset and seed retrieval}

To evaluate the retrieval quality of BindSeed within the MaSIF-seed framework,
SURFACE-Bind was used as an external reference resource \citep{balbi2026surfacebind}. The benchmark dataset
comprised 11 human cell-surface proteins representing seven protein families,
including G protein-coupled receptors, ion channels, ligand-gated receptors,
immunoglobulins, interferon receptors, cell-adhesion proteins, and interleukin
receptors.

For each target protein, MaSIF-site was applied to identify candidate
protein--protein interaction regions, and the 10 highest-ranking candidate
sites were retained. Each candidate site was subsequently queried against
BindSeed using the standard MaSIF-seed-search workflow. Candidate
$\alpha$-helical seeds were retrieved by comparing the complementary surface
descriptor of the target site with the precomputed molecular-surface
fingerprints stored in BindSeed.

\subsection{Binding-site matching between BindSeed and SURFACE-Bind}

Because the candidate binding sites generated from BindSeed and SURFACE-Bind
were obtained independently, binding sites were matched according to their
target-contact residues. For each seed--target complex, a target residue was
defined as a contact residue when any of its atoms was located within
4.5~\AA{} of any seed atom.

For each candidate binding site, contact-residue sets were extracted
independently from the 10 retained seed--target complexes. The intersection of
these 10 residue sets was defined as the hotspot-residue set for that site.
The same procedure was applied to both BindSeed and SURFACE-Bind candidates.

Using the SURFACE-Bind hotspot-residue set as the reference, the unidirectional
coverage of a BindSeed candidate site was calculated as

\begin{equation}
C_{\mathrm{SB}\rightarrow\mathrm{BS}}
=
\frac{
\left|H_{\mathrm{SB}}\cap H_{\mathrm{BS}}\right|
}{
\left|H_{\mathrm{SB}}\right|
},
\label{eq:site_coverage}
\end{equation}

where $H_{\mathrm{SB}}$ and $H_{\mathrm{BS}}$ denote the hotspot-residue sets
obtained from SURFACE-Bind and BindSeed, respectively. Candidate sites with a
coverage greater than 0.5 were considered to represent the same target-surface
region. Only successfully matched binding-site pairs were included in the
subsequent seed-level comparison.

\subsection{Seed-level scoring and comparative analysis}

For each matched target site, the complementary surface descriptor was compared
with candidate-seed fingerprints using Euclidean distance in the learned
descriptor space. Retrieved seeds were positioned relative to the target
protein through RANSAC-based rigid-body registration. Candidate conformations
containing severe steric conflicts were removed, and the remaining
seed--target complexes were evaluated using the Interface Post-Alignment
network implemented in MaSIF-seed.

Two metrics were used for seed-level evaluation. The post-alignment neural
network score (NN score) was obtained directly from the Interface
Post-Alignment network and was used to evaluate the geometric plausibility of
the registered seed--target interface. Higher NN scores indicate interfaces
that more closely resemble protein--protein interaction geometries learned by
the model.

The Descriptor Similarity Score was used to quantify molecular-surface
fingerprint agreement within the seed--target contact region:

\begin{equation}
S_{\mathrm{desc}}
=
\sum_{i,j\in\mathcal{C}}
\left(
\frac{1}
{\left\|
\mathbf{D}^{\mathrm{seed}}_i-
\mathbf{D}^{\mathrm{target}}_j
\right\|_2}
\right)^2,
\label{eq:descriptor_similarity}
\end{equation}

where

\begin{equation}
\mathcal{C}
=
\left\{
(i,j)\mid d_{ij}<1.5\,\text{\AA}
\right\}.
\label{eq:descriptor_contact_set}
\end{equation}

Here, $\mathcal{C}$ denotes the set of seed--target surface-point pairs
separated by less than 1.5~\AA{}, and $\mathbf{D}$ denotes the molecular
surface descriptor of the corresponding surface point. Higher Descriptor
Similarity Scores indicate stronger local geometric and physicochemical
agreement between the seed and target surfaces.

The same registration and scoring procedures were applied to candidates from
BindSeed and SURFACE-Bind. Differences were calculated as

\begin{equation}
\Delta S =
S_{\mathrm{BindSeed}}-
S_{\mathrm{SURFACE\mbox{-}Bind}}.
\label{eq:seed_score_difference}
\end{equation}

For each matched site, the reported site-level values were used directly in the
paired comparison shown in Table~\ref{tab:BindSeed_seed_level_comparison}; no
alternative aggregation was introduced during manuscript preparation.

\subsection{Binder-level benchmark design}

To evaluate whether $\alpha$-helical seeds retrieved from BindSeed could
support the construction of full-length protein binders, we established a
paired binder-level benchmark comparing a BindSeed-supported MaSIF-seed
workflow with standalone RFdiffusion3 (RFD3) \citep{butcher2025rfd3}.

A total of 15 target sites were included in the benchmark. For each target
protein, a candidate protein--protein interaction site was identified using
MaSIF-site. The same target structure and site definition were supplied to
both design workflows to ensure a matched comparison.

In the BindSeed-supported workflow, complementary $\alpha$-helical seeds were
retrieved from BindSeed using MaSIF-seed surface matching and positioned
relative to the target through rigid-body registration. The selected seeds
were subsequently grafted onto geometrically compatible protein scaffolds to
construct full-length binders.

In the standalone RFD3 workflow, binder structures were generated directly
against the same target sites without using BindSeed-derived motifs. Each
workflow produced five final binder candidates for each target site. Thus,
75 candidates were generated by each method, resulting in 150
binder--target complexes for comparative evaluation.

\subsection{Hybrid BindSeed--RFD3 motif-scaffolding strategy}

To investigate whether the scaffold-grafting stage limited the performance of
the conventional MaSIF-seed workflow, we developed a hybrid design strategy,
referred to as the Mix strategy.

For each target site, complementary $\alpha$-helical seeds were first
retrieved from BindSeed and spatially registered to the target using the
standard MaSIF-seed workflow. The registered seed was then supplied to RFD3 as
a structural motif constraint for full-binder generation. This design retained
the local seed--target interaction geometry identified by molecular-surface
matching while allowing RFD3 to generate the surrounding scaffold.

The Mix strategy and standalone RFD3 were evaluated using the same 15 target
sites. Each method generated five final binder candidates per target site,
using identical target-site definitions and candidate budgets. The five
candidate structures generated for each target site and method were retained
for subsequent interface evaluation.

\subsection{Structural preparation and interface evaluation}

All binder--target complexes generated by the BindSeed-supported, Mix, and
standalone RFD3 workflows were processed using the same structural preparation
procedure before evaluation. The prepared complexes were analyzed using
Rosetta InterfaceAnalyzer under identical parameter settings
\citep{leaverfay2011rosetta3}.

Four interface-quality metrics were recorded: interface $\Delta G$, interface
dSASA, interface packstat, and shape complementarity (SC). Interface
$\Delta G$ describes the energetic change associated with complex formation,
with more negative values indicating more favorable predicted interactions.
Interface dSASA measures the solvent-accessible surface area buried upon
complex formation. Interface packstat quantifies atomic packing density at the
interface, whereas SC measures geometric complementarity between the binder
and target surfaces. Higher values are preferred for dSASA, packstat, and SC.

For each target site and design workflow, the arithmetic mean of the five
binder candidates was used as the site-level representative value. Site-level
means were compared in a paired manner.

For the comparison between the BindSeed-supported workflow and RFD3,
differences were calculated as

\begin{equation}
\Delta M
=
M_{\mathrm{RFD3}}
-
M_{\mathrm{BindSeed}},
\label{eq:bindseed_rfd3_difference}
\end{equation}

where $M$ denotes the corresponding interface metric. Accordingly, a positive
difference in interface $\Delta G$ indicates a more favorable, more negative
value for the BindSeed-supported workflow, whereas a negative difference in
dSASA, packstat, or SC indicates a higher value for the BindSeed-supported
workflow.

For the comparison between the Mix strategy and RFD3, differences were
calculated as

\begin{equation}
\Delta M
=
M_{\mathrm{RFD3}}
-
M_{\mathrm{Mix}}.
\label{eq:mix_rfd3_difference}
\end{equation}

The same metric-specific directionality was applied when determining which
workflow performed more favorably at each target site.

\subsection{Experimental validation of designed binders}

Designed binders were evaluated through recombinant expression and purification,
biophysical affinity measurements, binding to target-expressing cells and
cell-based functional assays. The experimental systems and assay-specific
procedures used for these evaluations are described below.

\subsubsection{Cell culture} 
Human embryonic kidney 293T cells (ATCC, CRL-3216) and African green monkey kidney epithelial Vero cells (ATCC, CCL-81) were cultured in Dulbecco's modified Eagle medium (DMEM; Gibco, C11995500BT) supplemented with 10\% fetal bovine serum (FBS; ExCell, FSP500), 100~units/mL penicillin, and 0.1~mg/mL streptomycin (MACGENE, CC004) at 37$^\circ$C in a humidified atmosphere containing 5\% CO$_2$. Expi293F cells (Gibco, A14527) were maintained in suspension culture using a chemically defined medium (Cellwise, CW001) at 37$^\circ$C with 5\% CO$_2$ and agitation at 130~rpm. All cell lines were routinely tested for mycoplasma contamination during cell passage using the MycoBlue Mycoplasma Detector (Vazyme, D101-02) according to the manufacturer's instructions, and all tests were negative.

\subsubsection{Protein expression and purification} 
The fifth immunoglobulin-like domain of TrkA responsible for NGF binding was derived from canine TrkA (XP\_038527745.1, residues 194--410) and feline TrkA (XP\_023103311.1, residues 193--409). An interleukin-2 (IL-2) signal peptide (MYRMQLLSCIALSLALVTNS) was appended to the N terminus of each construct. For IL-31 (NP\_001159386.1, residues 27--159) and severe fever with thrombocytopenia syndrome virus glycoprotein Gn (SFTSV Gn; AQX34652.1, residues 20--340), the native signal peptides were replaced with the IL-2 signal peptide. All amino acid sequences were codon-optimized and cloned into the pCAGGS expression vector. A rigid $(\mathrm{EAAAK})_3$ linker followed by a $10\times$His tag was fused to the C terminus of each target protein. Proteins were expressed by transient transfection. Briefly, 400~$\mu$g of plasmid DNA was incubated with 1.2~mL of polyethyleneimine (PEI) transfection reagent (Polyplus, 24765-1) at room temperature for 15~min and then slowly added to 400~mL of Expi293F cells at a density of $2\times10^6$ cells/mL. After 96~h, the cultures were centrifuged at 3,900~rpm for 10~min at 4$^\circ$C. The supernatants were filtered through a 0.22~$\mu$m membrane and purified by Ni$^{2+}$ affinity chromatography using an ÄKTA Pure system (Cytiva) and Ni$^{2+}$ affinity resin (SUNRESIN, A4153201). Chromatography was performed using phosphate buffer containing 200~mM NaCl and 20~mM NaH$_2$PO$_4$/Na$_2$HPO$_4$ at pH~7.4. Contaminating proteins were removed using buffer containing 50~mM imidazole, and the target proteins were eluted using buffer containing 500~mM imidazole. IL-31 was dialyzed against phosphate-buffered saline (PBS) using a dialysis membrane with a molecular-weight cutoff of 7,000~Da (Solarbio, YA1076), whereas TrkA was dialyzed using a membrane with a molecular-weight cutoff of 8,000--14,000~Da (Solarbio, YA1072). IL-31 and TrkA were concentrated using ultrafiltration devices with molecular-weight cutoffs of 3~kDa and 10~kDa, respectively. The concentrated proteins were further purified by size-exclusion chromatography using a Superdex 75 column (Cytiva, 229148722). Protein concentrations were determined using a bicinchoninic acid assay (BCA; Thermo Fisher Scientific, 23227), and protein purity was assessed by sodium dodecyl sulfate--polyacrylamide gel electrophoresis (SDS--PAGE; EpiZyme, PG112). Mini-binder sequences were codon-optimized for expression in human cells and cloned into the pVRC3121 vector. Each coding sequence consisted of a Kozak sequence, a mouse immunoglobulin heavy-chain signal peptide (MGWSCIILFLVATATGVHS), the binder sequence, a GGGS linker, an EAAAK linker, and a human Fc tag. For initial enzyme-linked immunosorbent assay (ELISA) screening, 10~$\mu$g of the synthesized plasmid was transfected into 10~mL of Expi293F cells in a 50-mL culture tube using PEI. Cells were maintained in suspension at 180~rpm, 37$^\circ$C, and 5\% CO$_2$. After 72~h, the cultures were centrifuged at 3,900~rpm for 10~min at 4$^\circ$C. The supernatants were incubated overnight at 4$^\circ$C with Protein A beads (Beaver, 70804-5). After washing the beads with phosphate buffer, the bound proteins were eluted using 100~$\mu$L of 100~mM sodium citrate buffer at pH~3.0 and immediately neutralized using 10~$\mu$L of 1~M Tris--HCl at pH~8.0. Protein concentrations were determined using a NanoDrop spectrophotometer.

\subsubsection{Affinity assessment} 
Binder--target interactions were assessed using an Octet R8 molecular interaction analysis system (Sartorius). Target proteins were biotinylated using a Biotin-LC-NHS labeling kit (Beyotime, P0632S) and immobilized on streptavidin biosensors (SA biosensors; Sartorius, 18-5109). The running buffer consisted of PBS supplemented with 0.05\% Tween-20 and 1\% bovine serum albumin (BSA). After baseline stabilization, target-loaded biosensors were transferred into binder-containing solutions for the association phase and subsequently transferred into fresh running buffer for the dissociation phase. All experiments were performed at 30$^\circ$C with agitation at 1,000~rpm and a data-acquisition rate of 5~Hz. The concentrations of the immobilized target proteins and binders were 10~$\mu$g/mL and 50~$\mu$g/mL, respectively. The kinetic protocol consisted of baseline measurement for 60~s, target loading for 300~s, association for 300~s, and dissociation for 600~s. Instrument control and data acquisition were performed using Octet BLI Discovery software version 13.0. Signals obtained from biosensors without immobilized target protein were subtracted as background. Data were processed using Octet Analysis Studio software version 13.0.

\subsubsection{Construction of stable cell lines} 
Canine and feline TrkA coding sequences were separately cloned into the lentiviral backbone vector pLVX-IRES-Puro. The internal ribosome entry site (IRES) was positioned downstream of the TrkA stop codon, followed by the puromycin-resistance cassette. The lentiviral expression plasmid was co-transfected with the packaging plasmids psPAX2 and pMD2.G into 293T cells seeded in 100-mm dishes. Plasmids were transfected at a mass ratio of 24~$\mu$g lentiviral expression plasmid, 16~$\mu$g psPAX2, and 8~$\mu$g pMD2.G in 5~mL of Opti-MEM (Gibco, 31985070), using PEI as the transfection reagent. After 8~h, the transfection medium was replaced with DMEM supplemented with 2\% heat-inactivated FBS. At 48~h after transfection, the culture supernatant was collected and centrifuged at $1,500\times g$ for 10~min at 4$^\circ$C. The clarified supernatant was filtered through a 0.45~$\mu$m membrane and mixed with one-fifth volume of lentivirus concentration reagent (Genomeditech, GM-040801). The mixture was incubated overnight at 4$^\circ$C and subsequently centrifuged at $4,000\times g$ for 30~min at 4$^\circ$C. The supernatant was discarded, and the lentiviral pellet was resuspended in DMEM to one-hundredth of the original culture volume. 293T cells were seeded 12~h before infection to achieve approximately 80\% confluence. Each well of a six-well plate was infected with 10~$\mu$L of concentrated lentivirus. After 12~h, the medium was replaced with complete culture medium containing 1~$\mu$g/mL puromycin (Lablead, P0671). Following three consecutive passages under puromycin selection, the puromycin concentration was reduced to 0.5~$\mu$g/mL for routine maintenance.

\subsubsection{Flow cytometry} 
For validation of TrkA-expressing cell lines, cells were gently detached using trypsin (Thermo Fisher Scientific, 12604021), and enzymatic digestion was terminated using D-PBS supplemented with 10\% FBS. Cells were transferred into U-bottom 96-well plates at a density of $5\times10^6$ cells per well. Five microliters of Alexa Fluor 647-conjugated rabbit anti-human TrkA monoclonal antibody (ABclonal, A23974) was added to each well. Following incubation on ice for 20~min, cells were washed with D-PBS. Immediately before flow-cytometric analysis, 5~$\mu$L of 7-aminoactinomycin D (7-AAD; BD Biosciences, 51-68981E) was added to each well. Samples were mixed by pipetting and analyzed using a CytoFLEX LX flow cytometer (Beckman Coulter). For binder-binding assays, pretreated cells were incubated with 1~$\mu$g of binder protein per well on ice for 20~min. After washing, 50~$\mu$L of BF488-conjugated rabbit anti-human IgG (H+L) antibody (Bioss, bs-0297R-BF488), diluted 1:200, was added to each well. Cells were incubated on ice for an additional 20~min and washed with D-PBS. After addition of 7-AAD, samples were analyzed by flow cytometry.

\subsubsection{Virus neutralization assay} 
Binder protein (100~$\mu$L at 1~$\mu$g/$\mu$L) was mixed with 50~$\mu$L of SFTSV at $2\times10^3$ TCID$_{50}$/mL in a 96-well plate and incubated at 37$^\circ$C for 1~h. Subsequently, 50~$\mu$L of a Vero cell suspension at $3\times10^7$ cells/mL was added to each well, and the plates were incubated at 37$^\circ$C with 5\% CO$_2$ for 48~h. Viral infection was assessed by immunofluorescence assay. Within a biosafety cabinet, the culture supernatant was removed, and the cells were washed twice with 150~$\mu$L of PBS per well. The cells were then fixed and permeabilized using 100~$\mu$L of pre-chilled 80\% acetone at $-20^\circ$C for 30~min at room temperature. After three washes with PBS containing Tween-20 (PBST), 80~$\mu$L of rabbit anti-SFTSV nucleoprotein polyclonal antibody, diluted 1:200 in PBST containing 5\% BSA, was added to each well. The plates were incubated at 37$^\circ$C for 2~h. Following washing, 80~$\mu$L of Alexa Fluor 488-conjugated goat anti-rabbit IgG (H+L) antibody (1:2,000; Thermo Fisher Scientific, A-11008) was added to each well and incubated at 37$^\circ$C for 1~h. Fluorescence signals were evaluated using a fluorescence microscope.

\subsubsection{Biosafety statement} 
Cell-based SFTSV infection experiments and lentiviral packaging procedures were conducted in a Biosafety Level 2 laboratory in accordance with institutional biosafety requirements.

\backmatter

\section*{Supplementary information}

No supplementary files were included in the supplied reconstruction package.

\section*{Acknowledgements}

To be completed by the authors.

\section*{Declarations}

\noindent\textbf{Funding.} To be completed by the authors.

\noindent\textbf{Competing interests.} To be completed by the authors.

\noindent\textbf{Ethics approval and consent to participate.} To be completed by the authors for the experimental work described in Methods.

\noindent\textbf{Data availability.} To be completed with repository identifiers for the processed structures, seed fingerprints, benchmark inputs and candidate-level outputs.

\noindent\textbf{Code availability.} To be completed with versioned repositories, environment specifications and workflow entry points.

\noindent\textbf{Author contributions.} To be completed by the authors.

\bibliography{sn-bibliography}

\end{document}